# EuSpRIG at 25: From Cell Errors to Sociotechnical Risk in the Age of AI

Grenville J. Croll, EuSpRIG

grenvillecroll@gmail.com

## ABSTRACT

*Over the past twenty-five years, the EuSpRIG community has traced the evolution of spreadsheet risk from a relatively narrow concern with cell-level errors to a broad sociotechnical understanding of spreadsheet systems embedded in organisational governance. Early research established the empirical frequency of spreadsheet errors and the compounding probability of model failure. Subsequent work expanded toward prevention, auditing, lifecycle management, and maintainability, reframing spreadsheets as software artefacts with organisational consequences. In the most recent phase, the rapid integration of generative artificial intelligence into spreadsheet workflows has introduced new forms of opacity, acceleration, and governance complexity. This paper offers a reflective historical synthesis from the perspective of a twenty-five-year participant, arguing that EuSpRIG’s enduring contribution lies not merely in identifying spreadsheet errors but in progressively deepening the conceptual framework through which spreadsheet systems are understood and controlled.*

## 1. INTRODUCTION: WHY SPREADSHEETS REMAINED CRITICAL

A personal observation illustrates the scale of this transformation. Early in my career, I worked as a software engineer on the internationalisation of the Lotus 1-2-3 spreadsheet, adapting its codebase for European languages and markets. At that time, spreadsheets were understood primarily as personal productivity tools. Their design emphasised flexibility, immediate feedback, and ease of use rather than formal software engineering discipline or institutional governance. It is unlikely that their original designers anticipated that spreadsheets would evolve into critical infrastructure supporting major financial institutions, scientific research, and regulatory reporting. This historical discontinuity between original design assumptions and current operational roles helps explain many of the governance challenges that EuSpRIG has sought to address.

Following this period, I established two software and training businesses specialising in the development of utilities and enhancement tools for Lotus 1-2-3 and Excel, including printer drivers, graphics extensions, and statistical and programming libraries. This work illustrated an important structural transition: spreadsheets were no longer merely applications but had become platforms capable of supporting secondary software ecosystems. The existence of third-party enhancement tools reflected both the flexibility and the limitations of the spreadsheet model. As spreadsheets became more capable, they were increasingly used to implement complex computational and analytical systems. However, governance practices did not evolve at the same rate as technical capability. When this phase of spreadsheet ecosystem expansion drew to a close in the late 1990s, attention began to shift toward understanding and managing the risks associated with spreadsheet dependence. The establishment of EuSpRIG in 2000 can be understood as part of this broader historical transition—from spreadsheet development and extension toward spreadsheet governance and risk management.

Spreadsheets are among the most successful programming environments ever created. They are universal, flexible, low-barrier, and deeply embedded in organisational decision-making. From finance and engineering to logistics and public policy, spreadsheets have functioned as end-user development platforms long before that phrase entered mainstream discourse.

When EuSpRIG emerged in the late 1990s, spreadsheets were already ubiquitous. What was not yet widely acknowledged was their fragility. Early academic and practitioner investigations revealed that spreadsheets frequently contained errors, sometimes material ones, and often in critical business contexts. The spreadsheet was not merely a convenient calculation tool; it was a latent risk surface embedded in organisational infrastructure.

Over twenty-five years, EuSpRIG’s research trajectory can be understood as unfolding in four broad phases:

- Empirical discovery: Establishing the prevalence and probability of spreadsheet error.
- Control and prevention: Developing tools, education, auditing practices, and management frameworks.
- Lifecycle and complexity: Recognising spreadsheets as evolving software systems requiring maintainability and governance.
- AI-era transformation: Addressing new risks introduced by generative AI and increasingly powerful spreadsheet environments.

Throughout this evolution, the central theme has remained constant: spreadsheet risk is not merely a technical defect but a sociotechnical phenomenon requiring structured governance.

## 2. ERA I: THE EMPIRICAL SHOCK — SPREADSHEETS CONTAIN ERRORS

### 2.1 The Role of the EuSpRIG Horror Stories

An important and distinctive contribution of EuSpRIG has been the systematic collection and publication of spreadsheet “horror stories”—documented cases in which spreadsheet errors or structural weaknesses led to significant financial loss, operational disruption, or reputational damage. These cases served a critical function beyond anecdote. They provided concrete, relatable evidence that spreadsheet risk was not theoretical but operational and widespread. In many organisations, empirical error-rate studies alone were insufficient to motivate governance reform. However, documented failures affecting recognisable institutions created a powerful form of risk communication. The horror stories archive functioned as a form of institutional memory, preserving examples of spreadsheet-related failures that might otherwise have remained isolated and forgotten. Over time, this body of evidence helped shift organisational perception, supporting the transition from viewing spreadsheet error as an occasional nuisance to recognising spreadsheet risk as a structural governance issue.

### 2.2 Case Evidence: Early EuSpRIG Horror Stories and Financial Control Failures

The early empirical findings were reinforced by highly visible real-world failures catalogued in EuSpRIG’s “Spreadsheet Horror Stories” archive and analysed in conference papers. These cases demonstrated that spreadsheet error was not merely theoretical but operational and consequential.

One of the most instructive examples involved the Allied Irish Bank / Allfirst currency trading fraud. Spreadsheet links were manipulated in such a way that control reconciliations relied on compromised external references. The spreadsheet itself appeared internally consistent, yet the integrity of its data inputs had been undermined. This case illustrated a critical conceptual shift: spreadsheet correctness cannot be assessed solely at the level of internal formula logic. External link integrity and input provenance are equally fundamental components of spreadsheet reliability.

Similarly, spreadsheet failures documented in financial and operational contexts—including multi-million-dollar reporting errors—demonstrated that spreadsheets frequently functioned as de facto production systems without corresponding control structures. These failures emerged from ordinary spreadsheet usage patterns: incremental modification, informal sharing, and implicit trust in apparent correctness.

The earliest phase of EuSpRIG research focused on a deceptively simple question: how often are spreadsheets wrong?

Empirical studies demonstrated that non-trivial cell error rates were common in both laboratory and field settings. While the absolute percentage of erroneous cells might appear modest, the combinatorial effect across large models implied a high probability that any sufficiently complex spreadsheet contained at least one material error.

This probabilistic insight was transformative. The issue was not that some spreadsheets contained mistakes; it was that error was statistically normal.

Research synthesised in later reflective analyses reinforced this understanding: spreadsheet error is persistent, recurring, and resistant to naive elimination strategies. The fundamental challenge lay not merely in correcting individual defects but in addressing the structural conditions under which end-user programming occurs.

In this early period, spreadsheets were typically treated as static artefacts: files to be examined, audited, and corrected. The implicit model was similar to that of document proofreading. Errors were deviations from intended logic; the task was to find and fix them.

However, this framing, while essential, was incomplete.

The first generation of EuSpRIG research successfully established the existence of spreadsheet risk. But organisations required more than diagnosis; they required response.

## 3. ERA II: FROM ERROR RATES TO ORGANISATIONAL CONTROLS

### 3.1 Case Evidence: Spreadsheet Risk and the Global Financial Crisis

In my 2005 EuSpRIG paper, 'The Importance and Criticality of Spreadsheets in the City of London', I argued that spreadsheets had evolved beyond their original role as analytical tools and had become core operational infrastructure supporting major financial institutions.

Spreadsheet-based financial models were frequently treated as authoritative systems despite lacking the controls, validation procedures, and engineering discipline applied to conventional software systems.

At the time, this observation was primarily descriptive. However, it also implied a systemic vulnerability. If financial institutions relied on spreadsheet-based models whose correctness was assumed rather than independently verified, then institutional stability itself could become dependent on the integrity of spreadsheet logic.

The global financial crisis of 2007–2008 provided a stark illustration of this risk. Complex financial instruments, including collateralised debt obligations (CDOs), were priced and risk-assessed using models implemented largely in spreadsheets or spreadsheet-derived systems. These models incorporated assumptions regarding default correlation, liquidity, and market behaviour that proved to be invalid under stressed conditions.

In my subsequent paper, 'Spreadsheets and the Financial Collapse', I argued that spreadsheet-based implementation contributed to the fragility of these models. Spreadsheet environments facilitate rapid model construction and modification, but do not inherently enforce transparency, version control, or formal validation. As a result, model complexity can exceed the capacity for effective human verification.

The significance of this episode is not that spreadsheets caused the financial crisis. Rather, spreadsheets enabled the rapid development and widespread deployment of models whose limitations were insufficiently understood. Spreadsheet flexibility accelerated financial innovation, but governance mechanisms did not evolve at a comparable rate.

This case represents an important inflection point in EuSpRIG’s intellectual history. It demonstrated that spreadsheet risk is not confined to isolated operational errors but can contribute to systemic financial instability when embedded within critical institutional processes.

### 3.2 Case Evidence: Spreadsheet Estates and the Limits of Informal Control

Case evidence increasingly highlighted structural control failures rather than isolated formula errors. Discovery exercises often revealed thousands of spreadsheets supporting critical processes without formal ownership, documentation, or audit history. Senior management frequently had limited visibility into spreadsheet usage.

This visibility gap exposed a governance paradox: spreadsheets were trusted operational assets, yet existed outside formal asset management frameworks. Spreadsheet-based reporting chains often depended on fragile and undocumented interdependencies, reinforcing the need for systematic inventory and risk-based audit prioritisation.

The second phase marked a decisive shift from description to intervention.

### 3.3 The TEAM Framework

A significant conceptual advance during this period was the articulation of spreadsheet risk mitigation as a portfolio problem involving Tools, Education, Audit, and Management (TEAM). Rather than relying solely on error detection, the framework emphasised complementary control mechanisms:

- Tools to detect inconsistencies and structural anomalies.
- Education to improve modelling practice.
- Audit to provide independent verification.
- Management to embed governance and accountability.

This reframing recognised that spreadsheet risk is not reducible to individual carelessness. It arises within organisational contexts that incentivise rapid development, iterative change, and distributed ownership.

### 3.4 Risk Framing and Governance

My own work during this period emphasised that spreadsheet error must be understood within the broader discipline of risk management. Spreadsheets are operational assets. When they support financial modelling, forecasting, or resource allocation, errors translate into financial exposure.

The shift from “spreadsheet error” to “spreadsheet risk” was not semantic. It signalled integration with established governance frameworks. Once spreadsheet outputs inform strategic decisions, they fall within the domain of internal control systems, audit oversight, and regulatory accountability.

This governance turn professionalised the discourse. EuSpRIG increasingly engaged with risk managers, auditors, and compliance professionals. The annual conferences became a forum not merely for empirical findings but for operational strategies.

### 3.5 Discovery and Inventory

Another practical insight emerged: organisations frequently lacked visibility into their spreadsheet estates. Critical spreadsheets were often unregistered, locally stored, or informally maintained. Without inventory, control is impossible.

Automated discovery and risk assessment tools therefore became central. The problem expanded from “Is this spreadsheet correct?” to “Which spreadsheets matter most?”

This prioritisation logic—risk-based selection for audit—anticipated later developments in AI governance, where resource constraints similarly require targeted oversight.

### 3.6 Best Practice and Engineering Language

As spreadsheets grew in size and complexity, the community increasingly adopted software engineering language. Concepts such as modularity, separation of concerns, naming conventions, and documentation standards migrated into spreadsheet practice.

The spreadsheet was no longer treated as an informal calculation sheet but as a lightweight programming environment.

## 4. ERA III: SPREADSHEETS AS EVOLVING SOFTWARE SYSTEMS

### 4.1 Case Evidence: Spreadsheet Scale and Lifecycle Risk in Institutional Environments

Case studies revealed spreadsheet populations numbering in the hundreds of thousands within single organisations. Ownership was frequently ambiguous, and many spreadsheets persisted long after their creators had departed. Risk awareness existed without formal governance mechanisms.

### 4.2 Case Evidence: Spreadsheet Error in Scientific Research

Spreadsheet risk extended into scientific environments, where spreadsheets supported experimental analysis and data aggregation. Informal spreadsheet practices exposed research outputs to structural error risk, illustrating that spreadsheet risk affects knowledge production as well as operational decision-making.

By the 2010s, it was clear that spreadsheets do not exist as static artefacts. They evolve, accrete features, pass between users, and often outlive their creators.

### 4.3 Maintainability

Research into maintainability formalised concerns that practitioners had long recognised. Spreadsheets are frequently inherited. Poor structure, inconsistent formulas, and opaque logic impose cognitive burdens on successors.

Maintainability checklists and structural metrics provided a language for assessing long-term viability. This marked a further conceptual shift: spreadsheet risk was not only about correctness at time of creation but about degradation over time.

### 4.4 Understandability and Human Factors

Studies measuring formula understandability underscored the cognitive dimension of spreadsheet risk. Complex nested formulas, implicit dependencies, and inconsistent design patterns reduce transparency and increase error probability during modification.

Human factors research reinforced the sociotechnical perspective: spreadsheet systems reflect human cognition under constraints of time and expertise.

### 4.5 Audit Targeting and High-Risk Identification

As spreadsheet estates expanded, selective auditing became essential. Research explored methods for identifying high-risk spreadsheets based on structural indicators, usage patterns, and criticality.

This approach acknowledged that universal auditing is infeasible. Risk must be triaged.

### 4.6 Known Unknowns

Despite advances, uncertainties persisted. How effective are specific controls? How durable are educational interventions? What is the true rate of undetected material error?

The humility embedded in this phase was notable. The community recognised that spreadsheet risk is persistent because it is entangled with human cognition, organisational incentives, and technological affordances.

## 5. ERA IV: AI AND THE ACCELERATION OF SPREADSHEET RISK

### 5.1 Case Evidence: Experimental Evaluation of AI-Generated Spreadsheet Logic

Recent EuSpRIG research demonstrates that generative AI can produce syntactically correct formulas while still introducing semantic errors. This creates new forms of automation bias, as users may overestimate the correctness of AI-generated logic.

### 5.2 Case Evidence: Trust, Verification, and the New Audit Boundary

AI-assisted spreadsheet development expands audit boundaries beyond formula inspection to include process verification and provenance tracking. Spreadsheet governance must now address both human and machine-generated logic. The current phase introduces a qualitatively new variable: generative artificial intelligence.

### 5.3 AI as Formula Generator

Large language models can now generate Excel formulas, suggest data transformations, and explain existing logic. On the surface, this capability appears to reduce error by assisting users.

However, experimental studies presented at recent EuSpRIG conferences demonstrate mixed performance. AI-generated formulas may be syntactically correct yet semantically inappropriate. Confidence in AI output can exceed its accuracy.

This dynamic creates a new failure mode: automation bias amplified by plausibility.

### 5.4 Trust and Verification

The central issue becomes calibrated trust. When an AI produces a formula, who is accountable for its correctness? If the output appears coherent and authoritative, users may reduce verification effort.

The longstanding EuSpRIG maxim—“trust but verify”—acquires renewed urgency.

### 5.5 Acceleration and Sprawl

AI lowers the cost of spreadsheet creation. Models can be drafted rapidly, iterated quickly, and modified extensively. The likely consequence is increased spreadsheet sprawl.

Where earlier eras struggled with inventory and control, the AI era may magnify the scale problem.

### 5.6 Opacity and Provenance

AI introduces authorship ambiguity. A spreadsheet may contain logic generated through prompts, yet documentation of those prompts may be absent. Audit trails become more complex.

Traditional spreadsheet risk focused on formula transparency. AI risk adds prompt transparency.

### 5.7 Excel as a Programming Platform

Recent analyses describe modern Excel as approaching a full programming environment, incorporating functional abstractions and advanced data transformations. As complexity increases, so does the surface area for error.

The spreadsheet is no longer merely a grid; it is a programmable platform augmented by AI agents.

## 6. SYNTHESIS: PERSISTENT THEMES AND STRUCTURAL SHIFTS

### 6.1 Persistent Truths

The historical development of spreadsheet risk research over the past twenty-five years reveals both continuity and transformation. While the technological environment in which spreadsheets operate has evolved significantly, many of the fundamental characteristics identified in early EuSpRIG research remain directly relevant. Spreadsheet error has proven to be a persistent and structurally normal feature of end-user programming environments. This persistence arises not from individual incompetence, but from the intrinsic flexibility of spreadsheets and the organisational contexts in which they are used. Spreadsheets enable rapid development and adaptation, but this same flexibility makes it difficult to impose the kinds of formal design constraints, testing regimes, and governance structures that are standard in conventional software engineering.

One of the most important enduring insights is that spreadsheet risk cannot be understood solely as a technical problem. Spreadsheet reliability depends not only on formula correctness, but also on human factors, organisational incentives, and governance practices. Users operate under constraints of time, knowledge, and institutional pressure. In many environments, spreadsheets evolve incrementally in response to changing requirements, rather than being designed systematically from the outset. This evolutionary development process can lead to increasing structural complexity, reduced transparency, and growing difficulty in verifying correctness. As spreadsheets are modified, extended, and reused over time, they often become critical operational systems without ever undergoing formal engineering validation.

At the same time, the conceptual understanding of spreadsheet risk has expanded considerably. Early research focused primarily on measuring the frequency and probability of cell-level errors. These empirical findings were essential in establishing the existence and scale of the problem. However, subsequent work demonstrated that spreadsheet risk is not limited to individual errors, but arises from the broader lifecycle of spreadsheet systems. Issues such as maintainability, understandability, auditability, and governance emerged as central concerns.

The spreadsheet came to be recognised not as a static artefact, but as a dynamic computational system embedded within organisational processes.

This shift in perspective reflects a broader transition from viewing spreadsheet error as a localised defect to understanding spreadsheet risk as a systemic phenomenon. Rather than focusing solely on detecting and correcting individual errors, research increasingly emphasised the importance of structured governance frameworks, including inventory management, audit prioritisation, documentation practices, and user education. These approaches recognise that spreadsheet risk must be managed proactively throughout the lifecycle of spreadsheet systems, rather than addressed retrospectively after errors are discovered.

The emergence of large-scale spreadsheet estates further reinforced the importance of governance. As organisations accumulated thousands or even hundreds of thousands of spreadsheets, it became clear that spreadsheet risk could not be managed effectively through ad hoc or informal practices. Systematic approaches were required to identify critical spreadsheets, assess their risk, and allocate audit and control resources appropriately. Spreadsheet governance thus became an organisational responsibility rather than merely an individual user responsibility.

More recently, the integration of generative artificial intelligence into spreadsheet workflows has introduced new dimensions of both capability and risk. AI-assisted development accelerates spreadsheet creation and lowers barriers to implementing complex computational logic. However, it also introduces new forms of opacity, as the reasoning behind generated formulas may not be fully transparent to users. This development reinforces rather than diminishes the relevance of EuSpRIG’s longstanding insights. The fundamental challenge remains the same: ensuring the reliability of computational systems created and maintained by human users operating within flexible and evolving technological environments.

Taken together, these developments illustrate a clear historical trajectory. The focus of spreadsheet risk research has evolved from empirical measurement of error rates to a broader and more mature understanding of spreadsheet systems as sociotechnical artefacts requiring structured governance. The core technical mechanisms of spreadsheets have remained remarkably stable, but their organisational role has expanded dramatically. Spreadsheets have evolved from personal productivity tools into critical infrastructure supporting financial systems, scientific research, and organisational decision-making.

## 6.3 EuSpRIG’s Distinctive Contribution

The enduring contribution of EuSpRIG has been to document this evolution and to develop conceptual and practical frameworks for managing spreadsheet risk. By integrating empirical research, engineering principles, and organisational governance perspectives, the EuSpRIG community has helped transform spreadsheet risk from an informal concern into a recognised field of study and professional practice. This progression reflects not only technological change, but a deeper understanding of the relationship between computational tools, human users, and organisational systems.

EuSpRIG’s uniqueness lies in continuity. Unlike isolated academic investigations, it has sustained a community over decades, integrating empirical research, practitioner experience, and evolving technological realities.

Leadership continuity, institutional memory, and conference dialogue have enabled iterative refinement of the field.

## 7. THE GOVERNANCE TURN: A PERSONAL REFLECTION

As a long-standing participant and former Chair, I have observed that EuSpRIG’s resilience derives from its refusal to frame spreadsheets as inherently flawed tools. Instead, the community has treated them as powerful instruments requiring structured oversight.

My own emphasis has consistently been on risk framing. Spreadsheets are not problematic because they are simple; they are problematic because they are powerful and ubiquitous.

This framing aligns spreadsheet risk with broader organisational risk management disciplines. It situates spreadsheet control within internal audit, compliance, and executive oversight structures.

In retrospect, this governance integration may be one of EuSpRIG’s most durable contributions.

## 8. THE AI ERA AS CONTINUITY, NOT RUPTURE

It is tempting to interpret the emergence of generative artificial intelligence as a fundamental break with the past. However, from a EuSpRIG perspective, the AI era is better understood as a continuation and amplification of long-standing structural characteristics of spreadsheet use. Throughout their history, spreadsheets have provided a flexible and accessible computational environment in which users can construct models rapidly and adapt them in response to evolving requirements. This flexibility has always been accompanied by corresponding governance challenges, including limited formal validation, reliance on implicit assumptions, and the difficulty of verifying increasingly complex logic.

Generative AI does not remove these characteristics; rather, it intensifies them. By enabling users to generate formulas, transformations, and analytical structures more quickly, AI increases the speed at which spreadsheet systems can be created and modified. This acceleration has the potential to improve productivity, but it also increases the rate at which flawed logic can be introduced and propagated. The presence of plausible natural-language explanations accompanying AI-generated outputs may further increase user confidence in the correctness of spreadsheet models, even where underlying assumptions have not been fully examined.

At the same time, the fundamental nature of the spreadsheet as a sociotechnical system remains unchanged. Spreadsheet reliability continues to depend not only on technical correctness but on organisational practices, human judgement, and governance structures. AI alters the mechanism by which spreadsheet logic is produced, but it does not eliminate the need for verification, documentation, and oversight. In this sense, the AI era represents an evolution of the spreadsheet paradigm rather than its replacement. The core challenges identified by EuSpRIG over the past twenty-five years remain directly relevant, even as the tools used to construct spreadsheet systems become more powerful.

## 9. RESEARCH AGENDA FOR THE NEXT DECADE

The emergence of AI-assisted spreadsheet development highlights the continuing need for research and practical guidance in spreadsheet governance. While many of the principles established during EuSpRIG’s early years remain valid, their application must evolve to address new technological realities. In particular, the increasing automation of spreadsheet construction raises important questions regarding verification, accountability, and organisational responsibility.

One important area for future work is the development of audit frameworks specifically designed for AI-assisted spreadsheet systems. Traditional spreadsheet audit techniques focus on examining formulas and structural relationships. However, when spreadsheet logic is generated or influenced by AI systems, it becomes necessary to consider not only the resulting formulas but also the process by which they were created. This may include recording prompts, tracking revisions, and maintaining clear documentation of model provenance.

A second priority is the integration of automated testing and validation techniques into spreadsheet environments. Software engineering disciplines have long relied on regression testing, unit testing, and version control to manage complexity. Adapting these techniques to spreadsheet systems offers the potential to improve reliability while preserving the flexibility that makes spreadsheets valuable.

Education also remains a critical component of spreadsheet risk management. As AI tools become more widely used, spreadsheet users must develop the skills necessary to evaluate and verify machine-generated logic. This includes understanding the limitations of AI systems and recognising the continued importance of independent verification.

Finally, organisations must develop scalable governance frameworks capable of managing large and evolving spreadsheet estates. This includes maintaining inventories of critical spreadsheets, prioritising audit resources based on risk, and establishing clear accountability for spreadsheet integrity. The scale and speed of spreadsheet development are likely to increase further in the AI era, making effective governance both more challenging and more essential.

Together, these areas of focus represent a continuation of EuSpRIG’s longstanding mission: to improve the reliability and governance of spreadsheet systems in an environment of continuing technological change.

## 10. CONCLUSION

Over the past twenty-five years, EuSpRIG has documented and analysed the evolution of spreadsheet risk from a narrow technical concern into a broad organisational and systemic issue. Early research established that spreadsheet errors are both common and difficult to detect. Subsequent work demonstrated that these errors arise not only from individual mistakes but from structural characteristics of spreadsheet use, including flexibility, informal development practices, and the absence of formal governance.

As spreadsheets became more deeply embedded in financial, scientific, and organisational processes, the importance of governance, audit, and lifecycle management became increasingly clear. Spreadsheet risk was revealed to be a sociotechnical phenomenon, shaped by the interaction between human users, organisational incentives, and computational tools. EuSpRIG’s work helped to shift the conversation from error detection alone toward the broader goal of improving spreadsheet reliability through structured governance and professional practice.

The emergence of AI-assisted spreadsheet development represents the latest stage in this ongoing evolution. While AI introduces new capabilities and new risks, it does not fundamentally alter the underlying nature of spreadsheet systems. The need for verification, accountability, and governance remains as important as ever. Indeed, as spreadsheets become more powerful and easier to generate, these safeguards become increasingly critical.

Spreadsheets will continue to play a central role in organisational decision-making because they provide unmatched flexibility and accessibility. The challenge is not to eliminate spreadsheet risk, but to manage it effectively. The history of EuSpRIG demonstrates that this is both possible and necessary. By continuing to develop and promote effective governance practices, the EuSpRIG community can help ensure that spreadsheets remain valuable and reliable tools in an increasingly complex technological landscape.